\documentclass[letterpaper, 10 pt, conference]{ieeeconf}
\IEEEoverridecommandlockouts
\let\labelindent\relax
\usepackage{amsmath,amssymb,amsthm,mathtools}
\usepackage{microtype}
\usepackage{graphicx}
\usepackage{cite}
\usepackage{xcolor}
\usepackage[shortlabels]{enumitem}
\usepackage[hidelinks]{hyperref}
\usepackage[capitalise,nameinlink,noabbrev]{cleveref}

\newtheoremstyle{ieee}{3pt}{3pt}{\itshape}{\parindent}{\itshape}{:}{.5em}{}
\newtheoremstyle{ieeeup}{3pt}{3pt}{}{\parindent}{\itshape}{:}{.5em}{}
\theoremstyle{ieee}
\newtheorem{theorem}{Theorem}
\newtheorem{lemma}[theorem]{Lemma}
\newtheorem{proposition}[theorem]{Proposition}
\newtheorem{corollary}[theorem]{Corollary}
\theoremstyle{ieeeup}
\newtheorem{problem}[theorem]{Problem}

\crefname{problem}{Problem}{Problems}
\crefname{construction}{Construction}{Constructions}
\crefname{equation}{}{}

\setlist[enumerate]{label=(\alph*),ref=(\alph*),leftmargin=1.9em,itemsep=0pt,topsep=1pt,parsep=0pt}

\renewcommand{\Re}{\operatorname{Re}}
\renewcommand{\Im}{\operatorname{Im}}
\newcommand{\eps}{\varepsilon}
\newcommand{\iu}{\mathrm{i}}
\newcommand{\abs}[1]{\lvert #1\rvert}
\newcommand{\norm}[1]{\lVert #1\rVert}
\newcommand{\e}{\mathrm{e}}
\newcommand{\zb}{z_0}
\newcommand{\ProductPartition}{\textsc{Product Partition}}

\title{\LARGE\bf Scalar $H_\infty$ Rational Approximation Is NP-Hard}

\author{Reza Ghane, Babak Hassibi
\thanks{The authors are in the Department of Electrical Engineering, Caltech. Emails:
        {\tt\small \{rghanekh,hassibi\}@caltech.edu}}%
}
\begin{document}
\maketitle
\thispagestyle{empty}
\pagestyle{empty}

\begin{abstract}
We prove that for a given stable scalar transfer function $G$ the problem of finding a rational approximation of McMillan degree $m$ in $H_\infty$-norm is NP-hard when $m$ is part of the input. The proof reduces from \ProductPartition{}, which asks whether a group of positive integers can be split into two groups with equal products. From the integers we construct, in polynomial time, a function $G$ of degree $4m+8$. If a split exists, an explicit model of order $m$ has error below one. Conversely, the zeros and poles of every model of order at most $m$ with error at most one determine a split.  
\end{abstract}

\section{Introduction}\label{sec:intro}

In the scalar $H_\infty$ rational approximation problem, given a stable rational function $G$ and an order $m$, find a stable rational function $H$ of degree at most $m$ that minimizes $\norm{G-H}_\infty$, which, in approximation theory, is referred to as rational Chebyshev approximation on the unit disk~\cite{Trefethen1981}. In control and systems theory, it is known as the optimal $H_\infty$ model reduction problem~\cite{KavranogluBettayeb1993,Antoulas2005}: a system is
replaced by one of lower order, and the $H_\infty$ norm measures the
worst-case error over all frequencies.

The difficulty of the problem depends on the norm. It has been shown that for the approximation in Hankel norm, ~\cite{AAK1971}, the optimal error is a singular value of the Hankel operator of $G$, and ~\cite{Glover1984} showed how to compute the optimal approximations directly from a state-space model of $G$, with standard matrix computations. The Hankel norm is at most the $H_\infty$ norm, so this singular value is also a lower bound for the $H_\infty$ error, and it is not generally equal to the optimal $H_\infty$ error. For the $H_2$ norm, the standard algorithms only guarantee local optima ~\cite{Gugercin2008}. Grigoriadis~\cite{Grigoriadis1995} formulated $H_\infty$ model reduction with rank-constrained matrix inequalities. For the $H_\infty$ norm, no polynomial-time algorithm that finds the global optimum is known when $m$ is part of the input~\cite{Megretski2003}. We show
that there is none unless $\mathsf P=\mathsf{NP}$.

\begin{problem}\label{prob:main}
Given a stable scalar rational function $G$ and an order $m\ge1$, is there a stable rational function $H$ with
\[
\deg H\le m\quad\text{and}\quad\norm{G-H}_\infty=\max_{\abs z=1}\abs{G(z)-H(z)}\le1\,?
\]
The input lists $m$ and the rational coefficients of the reduced numerator and denominator of $G$ in binary. $H$ may have complex coefficients.
\end{problem}

We use the delay variable $z$, a stable function $G(z)$ does not have any poles in $\abs z\le1$. The McMillan degree of a reduced fraction $P/Q$ is $\max(\deg P,\deg Q)$, which is the usual system order. The threshold one in \cref{prob:main} is a normalization, since $G$ and $H$ can be scaled together. \Cref{cor:error} transfers the hardness to computing the optimal error.


\begin{theorem}\label{thm:main}
\cref{prob:main} is NP-hard, even for $G$ of degree $4m+8$ with simple poles. The same holds if we require degree exactly $m$, real coefficients, or both.
\end{theorem}

\subsection{The proof in five steps}

Given positive integers $a_1,\dots,a_m$, \ProductPartition{} asks whether some $I\subseteq\{1,\dots,m\}$ satisfies
\begin{equation}\label{eq:split}
\textstyle\prod_{i\in I}a_i=\prod_{i\notin I}a_i.
\end{equation}
We call such an $I$ a \emph{split}. The problem is NP-complete~\cite{Ng2010}. We first provide an outline of the proof of Theorem \ref{thm:main}.
\begin{enumerate}[label=\emph{Step \arabic*:},ref=\arabic*,leftmargin=0pt,itemindent=3.9em,labelsep=.4em,align=left]
\item\label{step:assume} We assume that a polynomial-time algorithm solves \cref{prob:main} for every $G$ and $m$ and outputs Yes or No.
\item\label{step:build} Take any $a_1,\dots,a_m$. Without knowing whether a split exists, we construct a function $G$ in polynomial time and we apply the algorithm to $(G,m)$ (\cref{sec:construct}).
\item\label{step:yes} If a split exists, we prove that there exists a rational $h$ of degree $m$ and $\eps>0$ such that $\norm{G-\eps^2h}_\infty<1$. Hence the algorithm outputs Yes. 
\item\label{step:no} If the algorithm says yes, then some $H$ of degree at most $m$ has $\norm{G-H}_\infty\le1$. We show that every such $H$ provides a split (\cref{sec:no}).
\item\label{step:end} Therefore, the algorithm says yes exactly when a split exists. It solves \ProductPartition{} in polynomial time, which is impossible unless $\mathsf P=\mathsf{NP}$ (\cref{sec:conclusion}).
\end{enumerate}
In other words, $(a_1,\dots,a_m)\mapsto(G,m)$ is a polynomial-time reduction from \ProductPartition{} to \cref{prob:main}. The proofs of all lemmata and of \cref{prop:complete} are in the appendix.

\subsection{Fixed order feasibility}
In this section we show that \cref{prob:main} can be solved in polynomial time if the algorithm is required only to work for a specific fixed $m$, independent of the degree of $G$.
\begin{proposition}\label{prop:fixed}
For each fixed $m$, \cref{prob:main} and its variants in \cref{thm:main} can be solved in polynomial time.
\end{proposition}

\begin{proof}
Write $G=U/V$ in lowest terms, where $U$ and $V$ have integer coefficients,
so that $\deg U,\deg V\le\deg G$, and $H=P/Q$ with $\deg P,\deg Q\le m$. Then $H$ is admissible exactly when, for all $z$,
\begin{itemize}
\item $Q(z)\ne0$ if $\abs z\le1$, and
\item $\abs{UQ-VP}^2\le\abs{VQ}^2$ if $\abs z=1$.
\end{itemize}
For degree exactly $m$, we also require that $P$ or $Q$ has a nonzero coefficient of $z^m$, and that $XP+YQ=1$ for some polynomials $X,Y$ of degree at most $m$. For real coefficients, we take $P$ and $Q$ real.

Hence, the question has the form ``do there exist real numbers such that for all real $\Re z$ and $\Im z$ certain polynomial equalities and inequalities hold?'' The unknown real numbers are the real and imaginary parts of the coefficients of $P$, $Q$, $X$ and $Y$. There are at most $8(m+1)$ of them. The number of polynomials is a constant. Their degree in all variables together, including the unknown coefficients, is at most $2(\deg G+m+1)$.

By \cite[Theorem~1.1]{Renegar1992I} (see also \cite{Renegar1992}), such a question can be decided in $(\deg G+m)^{O(m+1)}$ steps, times a polynomial in the number of bits of the coefficients of $U$ and $V$. This is polynomial for each fixed $m$, but not when $m$ is part of the input.
\end{proof}

\section{Step 2: Constructing G}\label{sec:construct}

\subsection{The notation and the definitions}\label{sec:param}

Fix positive integers $a_1,\dots,a_m$ and we may assume $a_i\ge2$ and if all of them are one, we use the equivalent input $2,2$ instead. Let $p_1,\dots,p_m$ be the $m$ smallest primes that divide none of the $a_i$, and let $b_1,\dots,b_{2m}$ be the distinct integers
\begin{equation}\label{eq:b}
p_1,\ \dots,\ p_m,\ a_1p_1,\ \dots,\ a_mp_m.
\end{equation}
The following lemma allows us to focus on partitions of equal size.

\begin{lemma}\label{lem:primes}
A split exists if and only if some $J\subseteq\{1,\dots,2m\}$ satisfies
\begin{equation}\label{eq:bsplit}
\textstyle\prod_{k\in J}b_k=\prod_{k\notin J}b_k.
\end{equation}
Every such $J$ has exactly $m$ elements.
\end{lemma}

Let for $1\le k\le 2m$
\begin{equation}\label{eq:param}
\begin{gathered}
r_k=\frac{b_k-1}{b_k+1},\qquad R(z)=z^{-m}\prod_{k=1}^{2m}(z-r_k),\\
B=\prod_{k=1}^{2m}b_k,\qquad M=8mB,\qquad\eps=M^{-9m}.
\end{gathered}
\end{equation}
Where $0 \le r_k \le 1$. As $r_k \in \mathbb{R}$,
\begin{equation}\label{eq:Rbar}
\overline{R(z)}=R(1/z)=z^{-m}\prod_{k=1}^{2m}(1-r_kz)\quad\text{for }\abs z=1.
\end{equation}

The \emph{grid points} are the following $4m+8$ points of the unit circle: the $4m+2$ solutions of $\zb^{4m+2}=-1$, the points $1$ and $-1$, and the four points $\e^{\pm\iu\eps^2}$ and $-\e^{\pm\iu\eps^2}$ next to them. Distinct grid points are at least $\eps^2/2$ apart. The solutions of $\zb^{4m+2}=-1$ are equally spaced.


\subsection{The function G}

For each grid point $\zb$, let $g_{\zb}$ be the complex number defined in \cref{tab:G}. It is the value that we want $G$ to have at $\zb$. We achieve this up to a small error, which comes from rounding and from the other terms of the sum below: by \cref{lem:G}(b), $\abs{G(\zb)-g_{\zb}}\le\eps^5$. We define
\begin{equation}\label{eq:G}
G(z)=\sum_{\zb}D_{\zb}\,\frac{\eps^8}{1+\eps^8-C_{\zb}z}.
\end{equation}
The sum is over all grid points. Here $C_{\zb}$ and $D_{\zb}$ are rational
approximations of $\bar z_0$ and $g_{\zb}$. For each grid point $\zb$ with
$\Im\zb\ge0$, we fix one choice of numbers $C_{\zb}$ and $D_{\zb}$ with
rational real and imaginary parts such that
\[
\abs{C_{\zb}-\bar z_0}\le\eps^{20}\quad\text{and}\quad
\abs{D_{\zb}-g_{\zb}}\le\eps^{20}.
\]
For $\zb=\pm1$ we choose real $C_{\zb}$ and $D_{\zb}$. For the other grid points, we take
$C_{\bar z_0}=\overline{C_{\zb}}$ and $D_{\bar z_0}=\overline{D_{\zb}}$. This
is consistent because $g_{\bar z_0}=\overline{g_{\zb}}$. The proof works for
every such choice, and \cref{lem:G}(a) shows that one can be computed in
polynomial time.
\begin{table}[t]
\caption{Definition of the numbers $g_{\zb}$, and what $\norm{G-H}_\infty\le1$ then implies, up to small errors (\cref{lem:forced})}
\label{tab:G}
\centering
\renewcommand{\arraystretch}{1.3}
\setlength{\tabcolsep}{4pt}
\footnotesize
\begin{tabular}{@{}lll@{}}
\hline
grid point $\zb$ & $g_{\zb}$ (with $R=R(\zb)$) & $H=H(\zb)$\\
\hline
\rule{0pt}{2.9ex}$\zb^{4m+2}=-1$ & $\bigl(2\eps+(1-2\eps^2)\zb^{2m+1}\bigr)R/\abs R$ & $\Im(H/R)\ge0$ or $\le0$\\
$1$ & $1+\eps^2-\eps^3$ & $\Re H\ge\eps^2$\\
$\e^{\pm\iu\eps^2}$ & $-1+\eps^2+\eps^3$ & $\Re H\le\eps^2$\\
$-1$ & $(-1)^m(1+\eps^2-\eps^3)$ & $\Re((-1)^mH)\ge\eps^2$\\
$-\e^{\pm\iu\eps^2}$ & $(-1)^m(-1+\eps^2+\eps^3)$ & $\Re((-1)^mH)\le\eps^2$\\
\hline
\end{tabular}
\end{table}

\Cref{lem:forced} proves the inequalities presented in the last column of \cref{tab:G}.
As we will see, this choice of $G$ will lead to accepting functions $H$ only if they yield a split. 


\begin{figure}[t]
\centering
\includegraphics{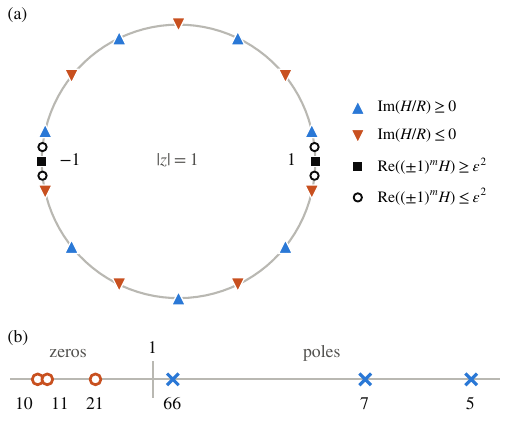}
\caption{(a) The grid points for $m=3$, and the inequalities that $G$ imposes there up to small errors. The points next to $\pm1$ are not to scale. $G$ has one pole next to each grid point, just outside the circle. (b) The function $h_J$ of \cref{sec:yes} for the integers $2,3,6$ and the split $2\cdot3=6$. Each $b_k$ gives a zero at $r_k$ or a pole at $1/r_k$, and is written below it. The two products agree: $10\cdot11\cdot21=5\cdot7\cdot66$.}
\label{fig:grid}
\end{figure}

\begin{lemma}\label{lem:G}
The function $G$ in \cref{eq:G} has the following properties.
\begin{enumerate}
\item $G$ has rational coefficients, is stable, has degree $4m+8$ and simple poles, and can be computed in polynomial time.
\item For $\abs z=1$ let $\zb$ be a grid point nearest to $z$, and put $K(z)=\eps^8/(1+\eps^8-\bar z_0z)$. Then $\abs{G(z)-g_{\zb}K(z)}\le\eps^5$. In particular, $\abs{G(\zb)-g_{\zb}}\le\eps^5$ for every grid point $\zb$.
\end{enumerate}
\end{lemma}

\section{Step 3: A Split Gives a Good Approximation}\label{sec:yes}

In this section we construct a candidate $H$ for solving \cref{prob:main}, given that a split exists. For $J\subseteq\{1,\dots,2m\}$ with $m$ elements, define
\begin{equation}\label{eq:hJ}
h_J(z):=\frac{\prod_{k\in J}(1+b_k)(z-r_k)}{\prod_{k\notin J}(1+b_k)(1-r_kz)}.
\end{equation}
So each $k$ gives either a zero at $r_k$ or a pole at $1/r_k$. On the unit circle $z-r_k=z\,\overline{(1-r_kz)}$, and therefore
\begin{equation}\label{eq:hR}
h_J(z)=R(z)\,\frac{\prod_{k=1}^{2m}(1+b_k)}{\prod_{k\notin J}(1+b_k)^2\abs{1-r_kz}^2}.
\end{equation}
Hence $h_J(z)$ is a positive multiple of $R(z)$. Since $(1+b_k)(1-r_k)=2$ and $(1+b_k)(1+r_k)=2b_k$,
\begin{equation}\label{eq:h1}
h_J(1)=1,\qquad h_J(-1)=(-1)^m\,\frac{\prod_{k\in J}b_k}{\prod_{k\notin J}b_k}.
\end{equation}
So $\abs{h_J(1)}=\abs{h_J(-1)}$ exactly when \cref{eq:bsplit} holds. 


For example, take the integers $2,3,6$ and the primes $5,7,11$. The $b_k$ are $5,7,11,10,21,66$. The split $2\cdot3=6$ corresponds to $10\cdot21\cdot11=5\cdot7\cdot66$. \Cref{fig:grid}(b) shows the zeros and poles of $h_J$. The following lemma establishes some properties of $h_J$.

\begin{lemma}\label{lem:hJ}
Let $J$ have $m$ elements.
\begin{enumerate}
\item $h_J$ is stable, has rational coefficients and degree exactly $m$.
\item If $\abs z=1$, then $1/B\le\abs{h_J(z)}\le B$ and $\abs{h_J'(z)}\le B^2$.
\end{enumerate}
\end{lemma}
The following proposition connects $h_J$ to \cref{prob:main} and shows that if there exists a split, then there is a good approximation of $G$.
\begin{proposition}\label{prop:complete}
If \cref{eq:bsplit} holds, then $H=\eps^2h_J$ satisfies $\norm{G-H}_\infty\le1-\eps^3/(2B)$.
\end{proposition}

The proof is in the appendix. It has two steps. First we show that for every grid point $\zb$
\begin{equation}\label{eq:atgrid}
\abs{g_{\zb}-H(\zb)}^2\le1-3\eps^3/B.
\end{equation}
Then we extend this bound to the whole unit circle, using that by \cref{lem:G}(b) each $z$ is only affected by the nearest grid point. 

\section{Step 4: A Good Approximation Gives a Split}\label{sec:no}

In this section, we argue that if some $H$ of degree at most $m$ satisfies $\norm{G-H}_\infty\le1$, then there exists a split for $(a_1, \cdots, a_m)$. First, we have the following technical lemma:
\begin{lemma}\label{lem:forced}
Let $H$ be a rational function with complex coefficients and $\norm{G-H}_\infty\le1$.
\begin{enumerate}
\item If $\zb^{4m+2}=-1$, then $\Im(\zb^{2m+1})=\pm1$ and
\[
\Im(\zb^{2m+1})\,\Im\bigl(H(\zb)\overline{R(\zb)}\bigr)\ge-3\eps\,\abs{H(\zb)R(\zb)}.
\]
\item If $\zb=1$ or $\zb=-1$, then
\begin{align*}
\Re\bigl(\zb^mH(\zb)\bigr)&\ge\eps^2-2\eps^3,\\
\Re\bigl(\zb^mH(\zb\e^{\pm\iu\eps^2})\bigr)&\le\eps^2+2\eps^3.
\end{align*}
\end{enumerate}
\end{lemma}

We consider $H=P/Q$ in lowest terms and for a polynomial $F$ of degree at most $m$ let $F^*(z)=z^m\,\overline{F(1/\bar z)}$ which is a polynomial of degree at most $m$, and $F^*=z^m\overline F$ on the unit circle. Define
\begin{multline}\label{eq:N}
L(z):=P(z)Q^*(z)\prod_{k=1}^{2m}(1-r_kz)\\
-P^*(z)Q(z)\prod_{k=1}^{2m}(z-r_k).
\end{multline}
This polynomial has degree at most $4m$. By \cref{eq:Rbar},
\begin{equation}\label{eq:Ncircle}
L(z)=2\iu z^{2m}\,\Im\bigl(P(z)\,\overline{Q(z)R(z)}\bigr)\quad\text{for }\abs z=1.
\end{equation}
Therefore, on the unit circle, $L(z)=0$ exactly when $H(z)/R(z)$ is real.

\subsection{Informal argument}

In this subsection, we provide an informal outline of the proof. 

We will show that $L(\zb)=0$ everywhere for the constructed $G$. Since $L$ has degree at most $4m$, it is sufficient to show that $L(\zb)=0$ at the $4m+2$ points with $\zb^{4m+2}=-1$. The polynomial $L$ is defined by $P$ and $Q$, but the condition $\norm{G-H}_\infty\le1$ only restricts the values of $H=P/Q$. So we first express $L(\zb)$ by $H(\zb)$. Let $H(z_0)\overline R(z_0)/ |R(z_0)|=x+\iu y$ with real $x$ and $y$. Then at $z = z_0$, we have $P\overline{QR}=\abs Q^2H\overline R=\abs Q^2\abs R(x+\iu y)$, and \cref{eq:Ncircle} gives
\begin{equation}\label{eq:zN}
\begin{aligned}
\zb L(\zb)&=2\iu\,\zb^{2m+1}\,\Im\bigl(P(\zb)\,\overline{Q(\zb)R(\zb)}\bigr)\\
&=2\iu\,\zb^{2m+1}\,\abs{Q(\zb)}^2\,\abs{R(\zb)}\,y.
\end{aligned}
\end{equation}
So $L(\zb)=0$ exactly when $y=0$.

Now we use $\abs{G-H}\le1$ at $\zb$. First let $\zb^{2m+1}=\iu$. By \cref{tab:G}, $G$ is $\iu R/\abs R$, up to small errors. Multiplying $G-H$ by $\overline R/\abs R$, which has modulus one, turns $G$
into $\iu$ and $H$ into $x+\iu y$. Hence, $\abs{G-H}\le1$ becomes
\[
x^2+(y-1)^2\le1,
\]
up to small errors. This implies $\abs x\le1$ and $0\le y\le2$. We only use $y\ge0$, because the other bounds say nothing about whether $y=0$. If $\zb^{2m+1}=-\iu$, we get $y\le0$ in the same way. So at each $\zb$ we know the sign of $y$, but not yet that $y=0$.

The numbers $\zb L(\zb)$ combine these signs. If $\zb^{2m+1}=\iu$, then $2\iu\,\zb^{2m+1}=-2$ and $y\ge0$. If $\zb^{2m+1}=-\iu$, then $2\iu\,\zb^{2m+1}=2$ and $y\le0$. So $\zb L(\zb)$ is real and $\le0$ in both cases, up to small errors. But
\begin{equation}\label{eq:sum}
\sum_{\zb^{4m+2}=-1}\zb L(\zb)=0,
\end{equation}
because $zL(z)$ contains only the powers $z,z^2,\dots,z^{4m+1}$, and each of them adds up to zero over these points. Numbers that are $\le0$ and add up to zero are all zero. Therefore, $L(\zb)=0$ at all $4m+2$ points, and hence $L=0$. 

\emph{Why $G$ forces $\abs{H(1)}=\abs{H(-1)}$:} By part (b) of \cref{lem:forced}, $\Re H(1)$ and $\Re((-1)^mH(-1))$ are both $\eps^2$, up to small errors. As we argued, $L=0$ everywhere which implies $H/R$ is real. Since $R(1)$ and $(-1)^mR(-1)$ are positive, $H(1)$ and $H(-1)$ are real. Hence, $\abs{H(-1)} \approx \abs{H(1)} \approx \eps^2$.

As $L=0$, at $z=r_k$ the last product in \cref{eq:N} is zero, which implies either $P(r_k)=0$ or $Q^*(r_k)=0$. In other words, $H$ has a zero at $r_k$ or a pole at $1/r_k$. There are $2m$ distinct numbers $r_k$, and $H$ has at most $m$ zeros and at most $m$ poles. Therefore, it has exactly $m$ of each, and $H$ is a constant multiple of some $h_J$. By \cref{eq:h1},
\[
\frac{\abs{H(-1)}}{\abs{H(1)}}=\frac{\prod_{k\in J}b_k}{\prod_{k\notin J}b_k}.
\]
Since $\abs{H(1)}\approx \abs{H(-1)}$, then $\prod_{k\in J}b_k \approx \prod_{k\notin J}b_k$, and \cref{lem:primes} gives a split. In the next subsection, we provide the formal proof.

\subsection{Formal proof}

For a polynomial $F$ let $\norm F_1$ be the sum of the moduli of its coefficients. Then $\abs{F(z)}\le\norm F_1$ if $\abs z\le1$.

From now on, let $H$ be a rational function with complex coefficients such
that $\deg H\le m$ and $\norm{G-H}_\infty\le1$. By \cref{lem:forced}(b),
$H\ne0$. So we can write
\begin{equation}\label{eq:HPQ}
H=\lambda\,P/Q,\qquad \lambda>0,\qquad \norm P_1=\norm Q_1=1,
\end{equation}
where $P/Q$ is in lowest terms: take any such fraction, divide $P$ and $Q$ by
$\norm P_1$ and $\norm Q_1$, and collect these numbers in $\lambda$. On the unit circle, $Q\ne0$ and $H\overline R=\lambda P\overline{QR}/\abs Q^2$. We define $L$ by \cref{eq:N}, so that \cref{eq:Ncircle}, \cref{eq:sum} and the first line of \cref{eq:zN} hold.

The proof proceeds by a similar argument as the previous section. \Cref{lem:Nsmall} shows that $L(\cdot)$ is almost zero. \Cref{lem:zp} deduces that each $r_k$ is almost a zero of $P$ or of $Q^*$. \Cref{lem:ends} compares $\abs P$ and $\abs Q$ at $1$ and $-1$. \Cref{lem:Hends} shows that $\abs{H(1)}$ and $\abs{H(-1)}$ are almost equal.

\begin{lemma}\label{lem:Nsmall}
Let $H$ be as in \cref{eq:HPQ}. Then the polynomial $L$ in \cref{eq:N} satisfies $\norm L_1\le M^{-7m}$.
\end{lemma}

\begin{lemma}\label{lem:zp}
Let $H$ be as in \cref{eq:HPQ}. There is a set $J\subseteq\{1,\dots,2m\}$ with exactly $m$ elements such that
\begin{align*}
\abs{P(r_k)}&\le M^{-3m}\quad\text{for }k\in J,\\
\abs{Q^*(r_k)}&\le M^{-3m}\quad\text{for }k\notin J.
\end{align*}
\end{lemma}

\begin{lemma}\label{lem:ends}
Let $H$ be as in \cref{eq:HPQ} and $J$ as in \cref{lem:zp}. Put $X=\prod_{k\in J}b_k$, $Y=\prod_{k\notin J}b_k$ and $\delta=M^{-2m}$. Then
\begin{align*}
(1-2\delta)X&\le\abs{P(-1)/P(1)}\le(1+2\delta)X,\\
(1-2\delta)Y&\le\abs{Q(-1)/Q(1)}\le(1+2\delta)Y,
\end{align*}
and $\abs{P(\pm1)}$ and $\abs{Q(\pm1)}$ are at least $1/(2B)$.
\end{lemma}

\begin{lemma}\label{lem:Hends}
Let $H$ be as in \cref{eq:HPQ} and $\delta=M^{-2m}$. Then $\eps^2(1-\delta)\le\abs{H(\zb)}\le\eps^2(1+\delta)$ for $\zb=\pm 1$.
\end{lemma}

\begin{proposition}\label{prop:sound}
If a rational function $H$ with complex coefficients and degree at most $m$ satisfies $\norm{G-H}_\infty\le1$, then a split exists.
\end{proposition}


\begin{proof}
Write $H$ as in \cref{eq:HPQ}, and let $J$, $X$, $Y$ and $\delta$ be as in
\cref{lem:ends}. By \cref{lem:Hends},
\[
1-3\delta\le\frac{1-\delta}{1+\delta}\le\left\lvert\frac{H(-1)}{H(1)}\right\rvert
\le\frac{1+\delta}{1-\delta}\le1+3\delta.
\]
Since $H=\lambda P/Q$, we have
$\abs{P(-1)/P(1)}=\abs{H(-1)/H(1)}\,\abs{Q(-1)/Q(1)}$. Hence, by \cref{lem:ends},
\begin{align*}
\frac XY&\le\frac{(1+3\delta)(1+2\delta)}{1-2\delta}\le1+8\delta,\\
\frac YX&\le\frac{1+2\delta}{(1-3\delta)(1-2\delta)}\le1+8\delta.
\end{align*}
As $\delta\le M^{-2}\le1/(64B^2)$, both quotients are less than $1+1/B$. If
$X>Y$, then $X\ge Y+1$ because $X$ and $Y$ are integers, and
$X/Y\ge1+1/Y\ge1+1/B$, a contradiction. The case $Y>X$ is the same. Hence
$X=Y$, which is \cref{eq:bsplit}, and \cref{lem:primes} gives a split.
\end{proof}

We never used that $H$ is stable. So \cref{thm:main} also holds if $H$ may have poles anywhere off the unit circle.

\section{Step 5: Proof of \cref{thm:main}}\label{sec:conclusion}

\begin{proof}[Proof of \cref{thm:main}]
Given $a_1,\dots,a_m$, compute $G$ in polynomial time. By \cref{lem:G}(a), it is stable, with simple poles and degree $4m+8$. There are four versions of the problem: the degree of $H$ is at most $m$ or
exactly $m$, and its coefficients are complex or real. If a split exists,
then by \cref{lem:primes} and \cref{prop:complete} there is a $J$ such that
$H=\eps^2h_J$ satisfies $\norm{G-H}_\infty<1$. By \cref{lem:hJ}(a), this $H$
is stable and has degree exactly $m$ and rational coefficients. So it
satisfies the conditions of all four versions. Conversely, if some $H$
satisfies the conditions of one version, then $\deg H\le m$ and
$\norm{G-H}_\infty\le1$, so a split exists by \cref{prop:sound}. So $(a_1,\dots,a_m)\mapsto(G,m)$ is a polynomial-time reduction from \ProductPartition{} to each version. As \ProductPartition{} is NP-complete, all four are NP-hard.
\end{proof}

We have the following corollary:

\begin{corollary}\label{cor:error}
Unless $\mathsf P=\mathsf{NP}$, there is no algorithm that takes $G$, $m$ and an integer $k\ge1$, returns a number that differs from the infimum of $\norm{G-H}_\infty$ over all stable $H$ of degree at most $m$ by at most $2^{-k}$, and runs in time polynomial in $k$ and the input length. The same
holds for degree exactly $m$, for real coefficients, or both.
\end{corollary}

\begin{proof}
Suppose that there is such an algorithm. Let $G$ be the function constructed from $a_1,\dots,a_m$. Choose $k$ with $2^{-k}\le\eps^3/(8B)$, run the algorithm on $G$, $m$ and $k$, and let $v$ be the number that it returns.

If a split exists, the infimum is at most $1-\eps^3/(2B)$ by \cref{prop:complete}, so $v\le1-3\eps^3/(8B)$. If no split exists, the infimum is at least $1$ by \cref{prop:sound}, so $v\ge1-\eps^3/(8B)$. So $v$ tells us whether a split exists.

Since $\eps=M^{-9m}$, we can take $k=O(m\log M)$, which is polynomial in the input length. So this would solve \ProductPartition{} in polynomial time.
\end{proof}

We note that in the above arguments, the substitution $s=(1-z)/(1+z)$ preserves degree, stability, rational coefficients and the norm and hence our results extend to continuous-time systems as well. A final remark is that the above result does not rule out polynomial-time algorithms that come within a fixed factor of the optimal error. We leave open whether such algorithms exist.

\section{Conclusion}

In this work, by constructing a specific rational function $G$, we showed that the NP-complete problem \ProductPartition{} reduces in polynomial time to the rational approximation of $G$ in $H_{\infty}$ norm which implies the NP-Hardness of the scalar $H_\infty$ rational approximation. 

\emph{Formal verification:} The construction and both directions of the proof have been checked in Lean~4 with mathlib. The code is available at \url{https://github.com/ReGhane/Hinf-Rational-Approximation/tree/main/arxiv_version_Lean}.
The main theorem \texttt{HinfSimple.verified\_reduction} covers \cref{thm:main} except for the running time. It states that $G$ is stable and has degree $4m+8$ and simple poles, that its coefficients have polynomially many bits, and that a split exists if and only if some $H$ is admissible in \cref{prob:main}, or in any of its variants in \cref{thm:main}. \Cref{cor:error} is covered in the same way. The running time of the construction, \cref{prop:fixed} and the NP-completeness of \ProductPartition{} are outside the formalization.

\section*{Appendix: Proofs}

\begin{proof}[Proof of \cref{lem:primes}]
Among the integers \cref{eq:b}, the prime $p_i$ divides only $p_i$ and $a_ip_i$, and each of them exactly once. So if \cref{eq:bsplit} holds, $J$ selects exactly one of these two integers for each $i$, and it has $m$ elements. Let $I$ be the set of $i$ for which it selects $a_ip_i$. Dividing \cref{eq:bsplit} by $p_1\cdots p_m$ gives \cref{eq:split}. Conversely, given a split $I$, let $J$ select $a_ip_i$ for $i\in I$ and $p_i$ for $i\notin I$.
\end{proof}

\begin{proof}[Proof of \cref{lem:G}(a)]
The poles $(1+\eps^8)/C_{\zb}$ are distinct and have modulus at least $(1+\eps^8)/(1+\eps^{20})>1$, and $D_{\zb}\ne0$. So $G$ is stable and nothing cancels. The terms for $\zb$ and $\bar z_0$ have conjugate coefficients, so $G$ has rational coefficients. Since $\eps=M^{-9m}$, the numbers $\eps^8$, $C_{\zb}$ and $D_{\zb}$ can be written with $O(m\log M)$ bits. Putting the $4m+8$ terms of \cref{eq:G} over a common denominator gives coefficients with $O(m^2\log M)$ bits. The grid points are numbers $\e^{\iu\theta}$ with explicit $\theta$, and $\abs{R(\zb)}\ge\prod_k(1-r_k)\ge1/B$. So $C_{\zb}$ and $D_{\zb}$ can be computed to the required accuracy in time polynomial in $m\log M$. This is polynomial in the input length, because the primes $p_i$ are small: every prime is at least $2$, so $a_1\cdots a_m$ has at most $\log_2(a_1\cdots a_m)$ prime factors. Hence the $p_i$ are among the first $m+\lfloor\log_2(a_1\cdots a_m)\rfloor$ primes, which are polynomial in the input length and can be found by trial division.
\end{proof}

\begin{proof}[Proof of \cref{lem:G}(b)]
Replacing $C_{\zb}$ by $\bar z_0$ and $D_{\zb}$ by $g_{\zb}$ in all terms changes $G$ by at most $\eps^6$ on the unit circle. After that, the term of a grid point $z_0'\ne\zb$ is at most $2\eps^8/\abs{z-z_0'}$ in modulus, because $\abs{g_{z_0'}}\le2$ and $\abs{1+\eps^8-\bar z_0'z}\ge\abs{1-\bar z_0'z}=\abs{z-z_0'}$. Since $\abs{z-z_0'}\ge\eps^2/4$, these $4m+7$ terms add up to at most $8(4m+7)\eps^6\le\eps^5/2$. The term of $\zb$ is $g_{\zb}K(z)$. At $z=\zb$ we have $K(\zb)=1$.
\end{proof}

\begin{proof}[Proof of \cref{lem:hJ}(a)]
The zeros $r_k$ lie inside the unit circle and the poles $1/r_k$ lie outside. So nothing cancels.
\end{proof}

\begin{proof}[Proof of \cref{lem:hJ}(b)]
Let $\abs z=1$. Then
\[
z-r_k=z\,\overline{(1-r_kz)},\quad\text{so}\quad\abs{z-r_k}=\abs{1-r_kz}.
\] Since $0<r_k<1$, this number lies between $1-r_k=2/(1+b_k)$ and $1+r_k=2b_k/(1+b_k)$. Hence
\[
2\le(1+b_k)\abs{z-r_k}=(1+b_k)\abs{1-r_kz}\le2b_k.
\]
The numerator and the denominator of $h_J$ have $m$ such factors each. So
\begin{align*}
\abs{h_J(z)}&\le\frac{\prod_{k\in J}2b_k}{2^m}=\prod_{k\in J}b_k\le B,\\
\abs{h_J(z)}&\ge\frac{2^m}{\prod_{k\notin J}2b_k}=\frac1{\prod_{k\notin J}b_k}\ge\frac1B.
\end{align*}
The logarithmic derivative $h_J'/h_J$ is a sum of $2m$ terms $1/(z-r_k)$ or $r_k/(1-r_kz)$, one for each $k$. Their moduli are at most $1/(1-r_k)\le b_k$, and $\sum_kb_k\le\prod_kb_k=B$ since $b_k\ge2$. So $\abs{h_J'(z)}\le B\,\abs{h_J(z)}\le B^2$.
\end{proof}

\begin{proof}[Proof of \cref{prop:complete}]
First we show \cref{eq:atgrid}. There are three kinds of grid points.

\emph{The points with $\zb^{4m+2}=-1$:} By \cref{eq:hR}, $h_J(\zb)$ is a positive multiple of $R(\zb)$, so
\[
H(\zb)=\eps^2\abs{h_J(\zb)}\,\frac{R(\zb)}{\abs{R(\zb)}}.
\]
With $g_{\zb}$ from \cref{tab:G}, we get
\begin{multline*}
g_{\zb}-H(\zb)=\\
\bigl(2\eps-\eps^2\abs{h_J(\zb)}+(1-2\eps^2)\zb^{2m+1}\bigr)\frac{R(\zb)}{\abs{R(\zb)}}.
\end{multline*}
Since $\zb^{2m+1}=\pm\iu$, the last term in the bracket is imaginary and the others are real. The fraction has modulus one. Hence
\begin{align*}
&\abs{g_{\zb}-H(\zb)}^2\\
&\ =(1-2\eps^2)^2+\bigl(2\eps-\eps^2\abs{h_J(\zb)}\bigr)^2\\
&\ =(1-4\eps^2+4\eps^4)+\bigl(4\eps^2-4\eps^3\abs{h_J(\zb)}+\eps^4\abs{h_J(\zb)}^2\bigr)\\
&\ =1+4\eps^4-4\eps^3\abs{h_J(\zb)}+\eps^4\abs{h_J(\zb)}^2\\
&\ \le1+4\eps^4-4\eps^3/B+\eps^4B^2,
\end{align*}
because $1/B\le\abs{h_J(\zb)}\le B$ by \cref{lem:hJ}(b). Since $\eps\le M^{-9}$ and $M\ge8B$, we have $\eps^4(4+B^2)\le\eps^3/B$. This gives \cref{eq:atgrid}.

\emph{The points $\zb=\pm1$:} By \cref{eq:h1,eq:bsplit}, $h_J(1)=1$ and $h_J(-1)=(-1)^m$. So $H(\zb)=\zb^m\eps^2$. By \cref{tab:G}, $g_{\zb}=\zb^m(1+\eps^2-\eps^3)$. Hence $\abs{g_{\zb}-H(\zb)}=1-\eps^3$.

\emph{The points $\zb=\e^{\pm\iu\eps^2}$ and $\zb=-\e^{\pm\iu\eps^2}$:} First let $\zb=\e^{\pm\iu\eps^2}$. The arc from $1$ to $\zb$ has length $\eps^2$, and $\abs{H'}=\eps^2\abs{h_J'}\le\eps^2B^2$ on it by \cref{lem:hJ}(b). Since $H(1)=\eps^2$, it follows that $\abs{H(\zb)-\eps^2}\le\eps^4B^2$. By \cref{tab:G}, $g_{\zb}=-1+\eps^2+\eps^3$. Hence
\begin{align*}
\abs{g_{\zb}-H(\zb)}&\le\abs{g_{\zb}-\eps^2}+\abs{\eps^2-H(\zb)}\\
&\le1-\eps^3+\eps^4B^2\le1-\eps^3/2.
\end{align*}
For $\zb=-\e^{\pm\iu\eps^2}$ the same argument applies on the arc from $-1$ to $\zb$. There $H(-1)=(-1)^m\eps^2$ and $g_{\zb}=(-1)^m(-1+\eps^2+\eps^3)$, and the factor $(-1)^m$ does not change the modulus.

In the last two cases $\abs{g_{\zb}-H(\zb)}^2\le(1-\eps^3/2)^2=1-\eps^3+\eps^6/4$. This is at most $1-3\eps^3/B$, because $B\ge a_1p_1^2\ge8$. So \cref{eq:atgrid} holds at all grid points.

Now let $\abs z=1$, with $\zb$ and $K(z)$ as in \cref{lem:G}(b). Then
\begin{multline*}
G(z)-H(z)=K(z)\bigl(g_{\zb}-H(\zb)\bigr)-\bigl(1-K(z)\bigr)H(z)\\
+K(z)\bigl(H(\zb)-H(z)\bigr)+\bigl(G(z)-g_{\zb}K(z)\bigr).
\end{multline*}
We bound the four terms on the right.

\emph{The first two terms:} We have
\[
\frac1{K(z)}=1+\frac{1-\bar z_0z}{\eps^8},\qquad \Re\frac1{K(z)}\ge1,
\]
because $\Re(\bar z_0z)\le\abs{\bar z_0z}=1$. Hence $\Re K(z)=\abs{K(z)}^2\,\Re(1/K(z))\ge\abs{K(z)}^2$, and
\[
\abs{K(z)}^2+\abs{1-K(z)}^2=1-2\Re K(z)+2\abs{K(z)}^2\le1.
\]
By \cref{lem:hJ}(b), $\abs{H(z)}=\eps^2\abs{h_J(z)}\le\eps^2B$. So the Cauchy--Schwarz inequality and \cref{eq:atgrid} give
\begin{align*}
&\bigl\lvert K(z)\bigl(g_{\zb}-H(\zb)\bigr)-\bigl(1-K(z)\bigr)H(z)\bigr\rvert\\
&\ \le\bigl(\abs{K(z)}^2+\abs{1-K(z)}^2\bigr)^{1/2}\\
&\qquad\cdot\bigl(\abs{g_{\zb}-H(\zb)}^2+\abs{H(z)}^2\bigr)^{1/2}\\
&\ \le\bigl(1-3\eps^3/B+\eps^4B^2\bigr)^{1/2}\\
&\ \le\bigl(1-2\eps^3/B\bigr)^{1/2}\le1-\eps^3/B.
\end{align*}
The last line uses $\eps^4B^2\le\eps^3/B$ and $(1-2x)^{1/2}\le1-x$ for $0\le x\le1/2$.

\emph{The third term:} It is zero if $z=\zb$, so let $z\ne\zb$. Since $\Re(1-\bar z_0z)\ge0$, adding $\eps^8$ to $1-\bar z_0z$ does not decrease its modulus. So
\[
\abs{1+\eps^8-\bar z_0z}\ge\abs{1-\bar z_0z}=\abs{z-\zb},
\]
and therefore $\abs{K(z)}\le\eps^8/\abs{z-\zb}$. The shorter arc from $\zb$ to $z$ has length at most $\frac{\pi}{2}\abs{z-\zb}\le2\abs{z-\zb}$, and $\abs{H'}\le\eps^2B^2$ on it by \cref{lem:hJ}(b). So $\abs{H(\zb)-H(z)}\le2\eps^2B^2\abs{z-\zb}$, and
\[
\abs{K(z)}\,\abs{H(\zb)-H(z)}\le2B^2\eps^{10}.
\]

\emph{The last term:} It is at most $\eps^5$ by \cref{lem:G}(b).

\emph{The sum:} Since $\eps\le M^{-9}$ and $M\ge8B$, we have $2B^2\eps^{10}+\eps^5\le\eps^3/(2B)$. Hence
\[
\abs{G(z)-H(z)}\le1-\frac{\eps^3}B+2B^2\eps^{10}+\eps^5\le1-\frac{\eps^3}{2B}.
\]
This holds for all $z$ with $\abs z=1$.
\end{proof}

\begin{proof}[Proof of \cref{lem:forced}(a)]
In this proof, $G$, $H$ and $R$ are evaluated at $\zb$. By \cref{tab:G}, $\abs{g_{\zb}}^2=1+4\eps^4$, so $\abs G\ge\abs{g_{\zb}}-\eps^5>1$ by \cref{lem:G}(b). Squaring $\abs{G-H}\le1$ gives $2\Re(\overline GH)\ge\abs G^2-1+\abs H^2\ge0$, and hence $\Re(\overline{g_{\zb}}H)\ge-\eps^5\abs H$. Write $H\overline R/\abs R=x+\iu y$ with real $x$ and $y$. As $\zb^{2m+1}=\pm\iu$, the last inequality says that
\[
2\eps x+(1-2\eps^2)\,\Im(\zb^{2m+1})\,y\ge-\eps^5\abs H.
\]
Since $\abs x\le\abs H$, it follows that $\Im(\zb^{2m+1})\,y\ge-3\eps\abs H$. Multiply by $\abs R$.
\end{proof}

\begin{proof}[Proof of \cref{lem:forced}(b)]
By \cref{tab:G,lem:G}(b), $\zb^mG(\zb)$ is $1+\eps^2-\eps^3$ and $\zb^mG(\zb\e^{\pm\iu\eps^2})$ is $-1+\eps^2+\eps^3$, up to errors of at most $\eps^5$. The function $H$ differs from $G$ by at most one.
\end{proof}

\begin{proof}[Proof of \cref{lem:Nsmall}]
Let $\zb^{4m+2}=-1$. On the unit circle, $\abs P\le1$, $\abs Q\le1$ and $\abs R=\prod_k\abs{z-r_k}\le4^m$. So \cref{eq:zN} and \cref{lem:forced}(a) give
\[
\zb L(\zb)\le6\eps\,\abs{P(\zb)Q(\zb)R(\zb)}\le6\cdot4^m\eps.
\]
These $4m+2$ real numbers add up to zero by \cref{eq:sum}. So none of them is less than $-(4m+1)\cdot6\cdot4^m\eps$, and hence $\abs{L(\zb)}\le6(4m+1)4^m\eps$ at all of these points. The coefficient of $z^j$ in $L$ is the average of $\zb^{-j}L(\zb)$ over these points, because all other powers average to zero. So it satisfies the same bound. As $L$ has at most $4m+1$ coefficients,
\[
\norm L_1\le6(4m+1)^24^m\eps\le M^{2m}\eps=M^{-7m}.\qedhere
\]
\end{proof}

\begin{proof}[Proof of \cref{lem:zp}]
By \cref{eq:N},
\[
L(r_k)=P(r_k)Q^*(r_k)\prod_l(1-r_lr_k).
\]
The product is at least $\prod_l(1-r_l)\ge1/B$, because $1-r_l=2/(b_l+1)\ge1/b_l$. So
\[
\abs{P(r_k)}\,\abs{Q^*(r_k)}\le B\norm L_1\le M^{-6m}.
\]
Let $J$ be the set of $k$ with $\abs{P(r_k)}\le M^{-3m}$. Then both inequalities of the lemma hold. It remains to count.

The numbers $1,r_1,\dots,r_{2m}$ lie in $(0,1]$ and are at least $1/B$ apart, because
\[
1-r_k\ge\frac1{b_k},\qquad\abs{r_k-r_l}=\frac{2\abs{b_k-b_l}}{(b_k+1)(b_l+1)}\ge\frac1{b_kb_l}.
\]
Let $F$ be a polynomial of degree at most $m$ with $\abs F\le M^{-3m}$ at $m+1$ of these numbers, say at $y_0,\dots,y_m$. Then
\begin{gather}
F(z)=\sum_{j=0}^mF(y_j)\prod_{l\ne j}\frac{z-y_l}{y_j-y_l},\notag\\
\norm F_1\le(m+1)(2B)^mM^{-3m}\le M^{-2m}.\label{eq:Fsmall}
\end{gather}
Since $\norm P_1=1$, $J$ has at most $m$ elements. Since $\norm{Q^*}_1=1$, its complement also has at most $m$ elements.
\end{proof}

\begin{proof}[Proof of \cref{lem:ends}]
The polynomial
\[
F(z)=P(z)-P(1)\prod_{k\in J}\frac{z-r_k}{1-r_k}
\]
is zero at $1$ and equals $P$ at $r_k$ for $k\in J$. So $\norm F_1\le\delta$ by \cref{eq:Fsmall}. Since $(1+r_k)/(1-r_k)=b_k$, the product has the value $(-1)^mX$ at $z=-1$. Its coefficients alternate in sign, so their moduli add up to $X$. Hence $1=\norm P_1\le\abs{P(1)}X+\delta$, that is, $\abs{P(1)}X\ge1-\delta$. Moreover, $\abs{P(-1)}$ differs from $\abs{P(1)}X$ by at most $\delta$. Dividing by $\abs{P(1)}X$ gives
\[
\left\lvert\frac{\abs{P(-1)}}{\abs{P(1)}X}-1\right\rvert\le\frac{\delta}{1-\delta}\le2\delta,
\]
which is the first line of the lemma. Since $X\le B$, we also get $\abs{P(1)}\ge(1-\delta)/X\ge1/(2B)$ and $\abs{P(-1)}\ge\abs{P(1)}X-\delta\ge1-2\delta\ge1/(2B)$. The same argument applies to $Q^*$ and the complement of $J$, and $\abs{Q^*(\pm1)}=\abs{Q(\pm1)}$.
\end{proof}

\begin{proof}[Proof of \cref{lem:Hends}]
The lower bound follows from \cref{lem:forced}(b). For the upper bound, note that $\abs{P(\zb)}$ and $\abs{Q(\zb)}$ are at least $1/(2B)$ by \cref{lem:ends}, and that $\abs{R(\zb)}\ge\prod_k(1-r_k)\ge1/B$. We have $R(\zb)=\zb^m\abs{R(\zb)}$. So the quotient of $\abs{\Im(\zb^mH(\zb))}$ and $\abs{H(\zb)}$ is
\[
\frac{\abs{\Im(P\overline{QR})}}{\abs{PQR}}=\frac{\abs L}{2\abs{PQR}}\le2B^3M^{-7m}\le M^{-4m}
\]
at $\zb$. Next, $\abs{P'}\le m$ and $\abs{Q'}\le m$ on the unit circle. So between $\zb$ and $\zb\e^{\iu\eps^2}$ the relative change of $P$ and of $Q$ is at most $2mB\eps^2$. The relative change of $H$ is at most $6mB\eps^2\le\eps$. Now \cref{lem:forced}(b) gives
\begin{align*}
\abs{H(\zb)}&\le\Re\bigl(\zb^mH(\zb)\bigr)+M^{-4m}\abs{H(\zb)}\\
&\le\eps^2+2\eps^3+(\eps+M^{-4m})\abs{H(\zb)},
\end{align*}
and the upper bound follows.
\end{proof}

\section*{Acknowledgment}
The authors used ChatGPT and Claude to help draft the manuscript, develop the details of the proofs, formalize results in Lean, collect references, and to produce \cref{fig:grid}.


\end{document}